\documentclass[10pt,twocolumn]{article}
\usepackage[margin=0.75in,columnsep=0.25in]{geometry}
\usepackage{mathptmx}
\usepackage{amsmath}
\usepackage{graphicx}
\usepackage{booktabs}
\usepackage{makecell}
\usepackage{xcolor}
\usepackage{amssymb}
\usepackage[hidelinks]{hyperref}

\newcommand{\res}{.}

\title{\textbf{NASReplayLab: An Experimental Analysis of Downlink NAS Replay Protection in the srsRAN 4G UE}}
\author{Saad Kabir Uddin\\ \normalsize Independent Researcher\\ \normalsize Dhaka, Bangladesh
\and Raihan Islam Arnob\\ \normalsize Dept. of Computer Science, Univ. of Lynchburg\\ \normalsize Lynchburg, VA, USA}
\date{}

\begin{document}
\maketitle

\begin{abstract}
Once NAS security is active, LTE signalling between a device (UE) and the
Mobility Management Entity (MME) is integrity protected, and the receiver
should accept each NAS COUNT value only once. We tested whether srsUE, the UE
in the open-source srsRAN~4G stack, enforces this for downlink messages. We
ran srsUE, srsENB and srsEPC over ZeroMQ loopback on one host, added logging
to the UE's NAS receive path that records delivery, integrity verification,
dispatch and drops, and modified the EPC to resend recorded NAS messages. We
compared four cases: a normal attach, a repeated plaintext Authentication
Request before security, a repeated integrity-protected EMM Information in
the same session, and an EMM Information from one session sent into another.
The UE rejected the message from the other session but accepted the repeated
protected message: both copies passed the integrity check, the handler ran
twice, and the stored receive COUNT went from 3 back to 2. The cause is in
\texttt{nas\_base::integrity\_check}, which builds the COUNT from the received
sequence number and stores it after any MAC match without checking that it
is newer than COUNT values already accepted. The same root cause was
reported for srsUE's 5G NAS in a public srsRAN issue; because the 4G and 5G
NAS classes share this function, our results independently confirm it on
the 4G EPS path, with packet-level evidence and a cross-context control.
Source inspection shows the same code on the current master branch. Each
case was run once with null ciphering, and EMM Information does not change
registration state.
\end{abstract}

\section{Introduction}
Several studies have found security flaws in LTE signalling by testing
implementations against the specification~\cite{hussain2018,shaik2016,
kim2019,park2022}. The NAS layer matters here because it authenticates the
subscriber, sets up the security context and controls registration. Once that
context exists, 3GPP requires NAS messages to be integrity protected and
replay protected~\cite{ts24301,ts33401}. TS~24.301 \S4.4.3.2 states that,
for a given EPS security context, a NAS COUNT value shall be accepted at most
once, and only if integrity verifies~\cite{ts24301}.

Open-source stacks such as srsRAN~4G~\cite{gomez2016} let us check this
directly in the code and in logs. They are also widely used in research and
teaching, so a flaw in them can affect experiments built on top of them.

We test the replay requirement on srsUE. To tell what happened to a repeated
message, we keep four questions apart: did the network carry the same bytes,
did the UE receive and verify them, did a handler run, and did the UE's EMM
state change. Our contributions are:
\begin{itemize}
  \item a software-only testbed (srsEPC, srsENB and srsUE over ZeroMQ
        loopback inside a rootless user and network namespace) with a runner
        that archives configuration, logs, captures and SHA-256 hashes for
        each run;
  \item logging in the srsUE NAS receive path that records delivery,
        integrity success, parsing and each drop reason, without changing
        which messages are accepted;
  \item an analysis script that decodes EMM and ESM messages from S1AP
        captures, including srsRAN's DLT~150 captures;
  \item a four-case experiment in which a repeated integrity-protected EMM
        Information was accepted and processed twice within one security
        context, while the same bytes were rejected in a different context;
  \item an independent confirmation, on the 4G EPS path, of a replay flaw
        in \texttt{nas\_base::integrity\_check} that was reported publicly
        for srsUE's 5G NAS~\cite{srsissue1580}, with a code trace showing
        that both stacks share the function and that it is unchanged, by
        source inspection, on the current master branch.
\end{itemize}
The limits of these results are listed in Section~\ref{sec:limits}.

\section{Background}
\paragraph{NAS security.} During attach the MME authenticates the UE with an
Authentication Request carrying RAND and AUTN, and then activates a NAS
security context with a Security Mode Command~\cite{ts24301}. Afterwards each
NAS message has a security header that indicates integrity protection, with
or without ciphering, a 32-bit MAC and an 8-bit sequence number. The sequence
number is the low byte of a 24-bit NAS COUNT that each side maintains per
direction; the receiver reconstructs the full COUNT from its local state and
the received sequence number, and the COUNT is an input to the integrity
algorithm~\cite{ts33401}. A correct MAC shows that a message was made with
the current key, not that it is new. Replay protection therefore depends on
the receiver refusing COUNT values it has already accepted.

\paragraph{Signalling path.} The MME carries downlink NAS in S1AP over SCTP to
the eNodeB, which places the NAS payload in an RRC message to the UE. Attach
Accept can instead arrive inside the S1AP Initial Context Setup. Uplink NAS
follows the reverse path.

\section{Testbed and Threat Model}
\begin{figure}[t]
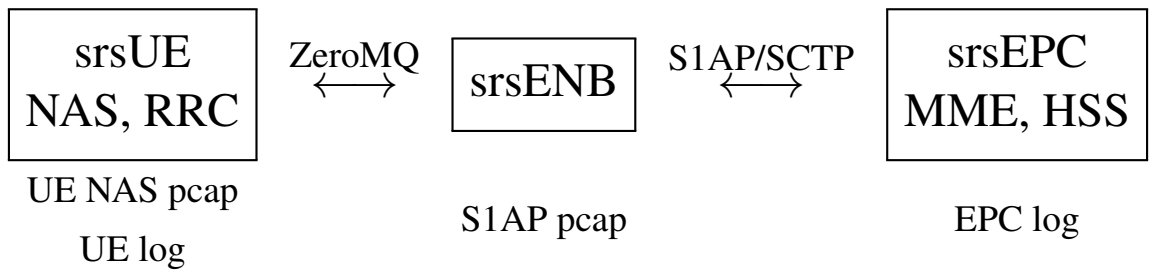

\centering\small
\setlength{\tabcolsep}{3pt}
\begin{tabular}{ccccc}
\fbox{\makecell{srsUE\\NAS, RRC}} & $\overset{\text{ZeroMQ}}{\longleftrightarrow}$ &
\fbox{\makecell{srsENB}} & $\overset{\text{S1AP/SCTP}}{\longleftrightarrow}$ &
\fbox{\makecell{srsEPC\\MME, HSS}} \\[2pt]
\makecell{\scriptsize UE NAS pcap\\\scriptsize UE log} & &
\makecell{\scriptsize S1AP pcap} & & \makecell{\scriptsize EPC log}
\end{tabular}
\caption{Testbed and observation points. All three processes share one
rootless network namespace on a single host.}
\label{fig:arch}
\end{figure}

\paragraph{Stack.} We use srsRAN~4G at base commit
\texttt{cc8f48a7}~\cite{gomez2016,srspinned} built with ZeroMQ support. srsEPC provides
the MME, HSS and S/P-GW; srsENB runs a 50-PRB cell; srsUE uses a soft USIM
with Milenage and synthetic subscriber credentials. ZeroMQ carries baseband
samples between UE and eNodeB over loopback (Fig.~\ref{fig:arch}); the eNodeB
relays NAS between S1AP and RRC. The MME is configured with EIA1 integrity and
EEA0 (null) ciphering. Table~\ref{tab:config} lists the settings that matter
for the experiments; the full configuration files are in the repository.

\begin{table}[t]
\centering\small
\caption{Testbed configuration.}
\label{tab:config}
\footnotesize
\begin{tabular}{ll}
\toprule
Item & Setting \\
\midrule
srsRAN 4G & commit \texttt{cc8f48a7}, built with ZeroMQ \\
Radio link & ZeroMQ over loopback, 23.04\,MHz base rate \\
Cell & EARFCN 3350, 50 PRB, MCC/MNC 001/01, TAC 7 \\
USIM & soft USIM, Milenage, synthetic IMSI, K, OPc \\
NAS security & EIA1 integrity, EEA0 (null) ciphering \\
Captures & S1AP (eNodeB), NAS (UE), EPC \\
UE logging & NAS at debug, RRC at info \\
Isolation & rootless user + network namespace \\
\bottomrule
\end{tabular}
\end{table}

\paragraph{Runner.} A shell runner re-executes itself inside an unprivileged
user and network namespace, so the S/P-GW can create its TUN interface
without changing the host. It starts EPC, then eNodeB (waiting for S1 setup),
then UE; waits for the UE to report a successful attach; holds the session so
post-attach downlink NAS is exchanged; and stops the stack UE first to avoid
an S1 shutdown race. Each run is archived with its configuration snapshots,
logs, captures and SHA-256 hashes. srsUE persists its NAS security context to
a file between runs, so by default the runner moves any stored context aside
to force a fresh IMSI attach, and it redacts $K_{ASME}$ from the archived copy.

\paragraph{Instrumentation.} We patch \texttt{nas::write\_pdu} in srsUE to log
a tagged record at four points: \emph{delivered} (with security header type,
whether a context exists, the receive COUNT on entry and length);
\emph{integrity\_ok} (receive COUNT before and after the check); \emph{parsed}
(message type); and \emph{dropped} with a reason (integrity failure, bad
security header, or plaintext not allowed). The patch adds logging only; it
does not alter which messages are accepted. A run's test identifier is
passed through the environment so that every record can be attributed.

\paragraph{Duplication.} The duplicate and cross-session messages were
produced by a locally modified srsEPC that re-sends a recorded NAS payload in
a further S1AP downlink message. Duplication is disabled by default and
controlled only by that build and its environment.

\paragraph{Threat model.} The conditions correspond to an attacker who can
re-send downlink NAS bytes previously sent to the UE, but who does not know
the subscriber key or the NAS keys and cannot compute a valid MAC for new
content. We model the re-sent message at the MME so that it reaches the UE
through the normal S1AP and RRC path; we do not model how an attacker would
inject it over the air.

\paragraph{Analysis.} A Python tool runs TShark on the S1AP capture and exports,
for each EMM and ESM message, the frame number, capture-relative time,
direction (from the S1AP procedure), message name and type code. A second
script draws the logical sequence.

\section{Methodology}
We compare four conditions (Table~\ref{tab:conditions}). Before them, a set
of baseline runs checked that the stack attaches, that a fresh attach and an
attach reusing a stored context both work, that one downlink message
traverses delivery, integrity and dispatch, and that teardown sends a Detach
Request.

\begin{table}[t]
\centering\small
\caption{Experimental conditions.}
\label{tab:conditions}
\begin{tabular}{lll}
\toprule
Test & Security state & Message duplicated \\
\midrule
T0 & full attach & none (control) \\
T1 & before security & Authentication Request \\
T2 & after security, same ctx. & EMM Information \\
T3 & after security, new ctx. & \makecell[l]{EMM Information\\from session A} \\
\bottomrule
\end{tabular}
\end{table}

\begin{table*}[t]
\centering\small
\caption{Observations per condition, one representative run each. ``Delivered''
and ``Integrity'' come from the UE's instrumentation records; ``Handler'' from
the handler's log record or the UE's response; ``State / response'' separates
EMM registration state from NAS COUNT updates and outgoing responses.}
\label{tab:results}
\begin{tabular}{lcccccl}
\toprule
Test & Same bytes on S1AP & Delivered & Integrity & Handler & State / response & Outcome \\
\midrule
T0 & --- & yes & pass & yes (once) & normal attach & accepted \\
T1 & \makecell{yes, frames 4 and 6} & yes ($\times$2) & n/a (plaintext) & yes ($\times$2) & \makecell{two Auth. Responses\\(frames 5 and 7)} & accepted \\
T2 & \makecell{yes, 51 bytes,\\frames 12 and 13} & yes ($\times$2) & pass ($\times$2) & yes ($\times$2) & \makecell{rx COUNT 3$\to$2 at gate;\\no EMM change observed} & accepted twice \\
T3 & \makecell{yes, session B frame 13\\= session A frame 12} & yes & fail & no & none & dropped \\
\bottomrule
\end{tabular}
\end{table*}

\paragraph{Evidence criteria.} For each condition we ask four questions and
answer each from a specific source. \emph{Same bytes?} Compare the encoded NAS
payloads in the S1AP frames. \emph{Received and verified?} Check the UE's
delivery and integrity records. \emph{Processed?} Check for the handler's log
record or an outbound response. \emph{State changed?} Distinguish changes in
EMM registration state from NAS COUNT updates and outgoing responses, which
are not state changes in the registration sense.

\section{Results}

\subsection{Normal attach}
\begin{figure}[t]
\centering
\includegraphics[width=\columnwidth]{\res/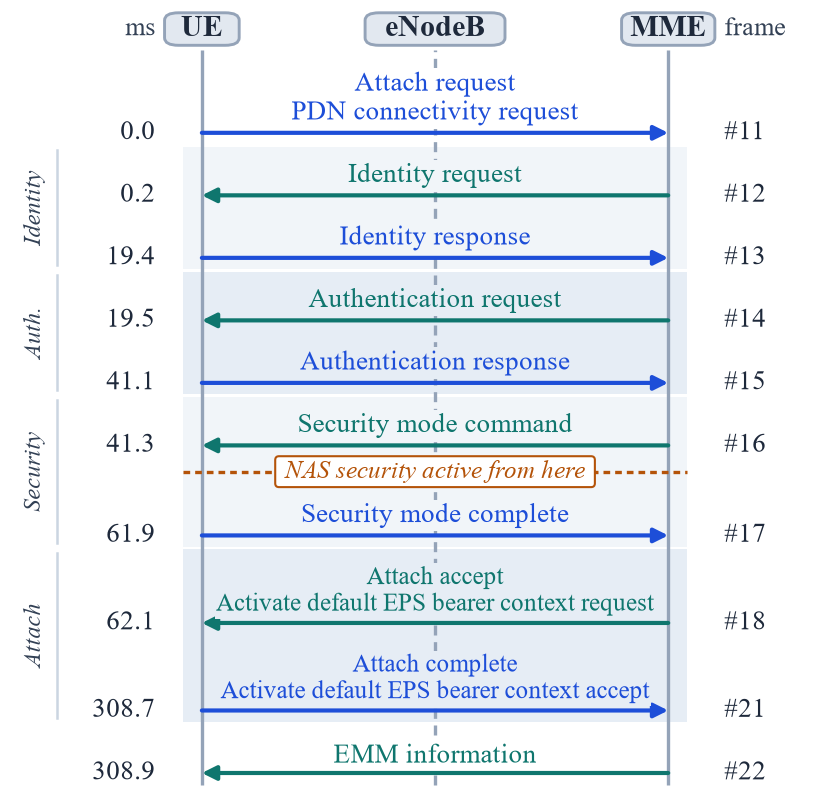}
\caption{Normal attach as decoded from the S1AP capture. Blue: uplink; green:
downlink; shaded bands group NAS procedures. Left: time in ms from the Attach
Request; right: S1AP frame number. Messages sharing a frame are an EMM
message with an embedded ESM message.}
\label{fig:attach}
\end{figure}

Fig.~\ref{fig:attach} shows the normal attach decoded from the eNodeB's S1AP
capture. The UE sent an Attach Request with an embedded PDN Connectivity
Request; the MME requested its identity, authenticated it and activated
security; and the Attach Accept, carrying the default bearer activation,
arrived 62\,ms after the Attach Request. The UE sent Attach Complete at
309\,ms and received an EMM Information immediately afterwards. The UE
obtained IP address 172.16.0.2. With instrumentation (T0), the UE logged the
protected Attach Accept and EMM Information passing the integrity gate and
processed one EMM Information.

\subsection{Duplicate before security (T1)}
Frames 4 and 6 of the S1AP capture held identical plaintext Authentication
Requests, and the UE answered each, in frames 5 and 7. This is the expected
behaviour: before a security context exists there is nothing to verify, and
TS~24.301 lets a UE process a plaintext Authentication Request. T1 only
confirms that duplicates reach the UE.

\subsection{Duplicate within one context (T2)}
S1AP frames 12 and 13 held identical 51-byte integrity-protected EMM
Information payloads (security header type 2, message type 0x61). Both
appeared in the UE's NAS capture as frames 8 and 9; both produced a
\emph{delivered} and an \emph{integrity\_ok} record; and the EMM Information
handler logged twice. The duplicate's integrity record showed the receive
COUNT moving from 3 to 2.

\paragraph{Root cause in the source.} In the protected path, \texttt{nas::write\_pdu} calls
\texttt{nas\_base::integrity\_check} before dispatch. That function estimates
the receive COUNT by keeping the stored overflow bits and substituting the
received sequence number,
\[
  \mathit{count\_est} = (\mathit{rx\_count} \mathbin{\&} \texttt{0x00FFFF00}) \mid \mathit{SQN},
\]
computes the expected MAC with $\mathit{count\_est}$ and compares it with the
received MAC. If they match, it sets $\mathit{rx\_count} \leftarrow
\mathit{count\_est}$ whenever the two differ, including when
$\mathit{count\_est}$ is smaller. Nothing compares $\mathit{count\_est}$ with
COUNT values already accepted. Message handlers, including
\texttt{parse\_emm\_information}, then increment $\mathit{rx\_count}$.
Fig.~\ref{lst:check} shows the relevant lines.

\begin{figure}[t]
\centering
\begin{minipage}{0.97\columnwidth}
\scriptsize
\begin{verbatim}
// srsue/src/stack/upper/nas_base.cc @ cc8f48a7 (excerpt)
bool nas_base::integrity_check(byte_buffer_t* pdu)
{
  ...
  uint32_t count_est = (ctxt_base.rx_count & 0x00FFFF00u)
                       | pdu->msg[seq_offset];
  integrity_generate(&ctxt_base.k_nas_int[16], count_est,
                     SECURITY_DIRECTION_DOWNLINK,
                     &pdu->msg[seq_offset],
                     pdu->N_bytes - seq_offset, &exp_mac[0]);
  for (int i = 0; i < 4; i++)
    if (exp_mac[i] != mac[i])
      return false;              // MAC mismatch
  // Updated local count (according to
  // TS 24.301 Sec. 4.4.3.3)
  if (count_est != ctxt_base.rx_count)
    ctxt_base.rx_count = count_est;  // may move backwards
  return true;
}

// srsue/src/stack/upper/nas.cc, after dispatch
void nas::parse_emm_information(...)
{ ...; ctxt_base.rx_count++; }
\end{verbatim}
\end{minipage}
\caption{The receive-COUNT logic in srsUE, abridged (logging and size checks
removed; comments marked ``may move backwards'' and ``MAC mismatch'' are
ours). The same code is on master at \texttt{9d2aac7d}. Excerpt from srsRAN~4G,
\copyright{}~Software Radio Systems Limited, AGPL-3.0-or-later.}
\label{lst:check}
\end{figure}

The source comment cites TS~24.301 \S4.4.3.3, which does require the
receiver to replace its stored COUNT with the estimated one after a
successful check~\cite{ts24301}. The code implements that step but not the
two rules around it. \S4.4.3.1 requires the receiver to increment the
overflow counter when the estimated sequence number wraps around, and its
NOTE~0 states that, when estimating a COUNT, the receiver must ensure each
value is accepted at most once as in \S4.4.3.2. The same subclause defines
the stored downlink COUNT as the \emph{largest} COUNT used in a successfully
checked message. srsUE keeps the stored overflow bits as they are, so a
lower sequence number produces a lower COUNT rather than a wrapped one, and
nothing refuses a COUNT already accepted.

\begin{table}[t]
\centering\small
\caption{Receive COUNT around the integrity check. T2 values come from the
UE's instrumentation records and the code in Fig.~\ref{lst:check}; for
T3 the UE logged equal estimated and received counts before the MAC
failure.}
\label{tab:count}
\footnotesize
\setlength{\tabcolsep}{3pt}
\begin{tabular}{lccccc}
\toprule
Message & SQN & \makecell{\textit{count\_est}} & MAC & \makecell{rx\_count\\after check} & \makecell{rx\_count\\after handler} \\
\midrule
T2 original  & 2 & 2 & pass & 2 & 3 \\
T2 duplicate & 2 & 2 & pass & \textbf{2} (was 3) & 3 \\
T3 injected  & --- & = SQN & fail & unchanged & --- (dropped) \\
\bottomrule
\end{tabular}
\end{table}

This matches the T2 log (Table~\ref{tab:count}). The original EMM Information carried
$\mathit{SQN}=2$; it was verified with COUNT~2 and the handler advanced
$\mathit{rx\_count}$ to~3. The duplicate carries the same $\mathit{SQN}=2$,
so $\mathit{count\_est}=2$, the MAC computed with COUNT~2 matches, and
$\mathit{rx\_count}$ is set from 3 back to 2 before the handler runs again
and returns it to~3. The 3$\to$2 transition is therefore the integrity
event, not the final counter of the run. We inspected, but did not build or
run, the srsRAN~4G \texttt{master} branch as of 2~December~2026 (commit
\texttt{9d2aac7d}~\cite{srsmaster}); its estimate-and-overwrite logic is
unchanged. Because the testbed uses EIA1, the replay requirement applies;
TS~24.301 exempts only EIA0~\cite{ts24301}.

\paragraph{Relation to a prior report.} An open srsRAN issue filed on
17~November~2026~\cite{srsissue1580} reports the same root cause for srsUE's
5G NAS in standalone mode, including a receive COUNT rolling back from 3 to
2. Both the 4G class \texttt{nas} and the 5G class \texttt{nas\_5g} inherit
\texttt{nas\_base} and call the same \texttt{integrity\_check}, so this is one
flaw that affects both stacks. Our T2 result confirms it independently on
the 4G EPS path, with S1AP-level evidence that the repeated bytes were
identical; T3 adds that a protected message from another context is still
rejected.

We saw no change in EMM registration state. EMM Information only carries
network names and time, so handling it twice does no harm by itself. The
problem is that the duplicate was not rejected. Other integrity-protected
downlink messages go through the same check, but we did not test them.

\subsection{Duplicate across contexts (T3)}
In session A we captured the 51-byte protected EMM Information (T3a). In a
fresh session B, with new authentication and therefore new NAS keys, S1AP
frame 13 carried exactly those bytes, differing from session B's own frame~12
(T3b). The UE logged one successful local EMM Information, then a
\emph{delivered} record for the injected message followed by an integrity
failure and a drop before dispatch. The UE's log shows equal candidate and
received counts in the MAC comparison, so the failure is consistent with the
different key rather than a COUNT mismatch.

\section{Discussion and Limitations}\label{sec:limits}
\textbf{Replay protection versus integrity.} T2 and T3 together show what the
integrity check does and does not do in this build. It rejects a message made
under another key, but it accepts a message made under the current key a
second time, and it lets the receive COUNT move backwards. TS~24.301
\S4.4.3.2 requires a receiver to accept each NAS COUNT value at most
once~\cite{ts24301}, which suggests a candidate fix: after a successful MAC
check, reject the message if the estimated COUNT is not greater than the
highest COUNT already accepted, and never move the stored COUNT backwards.
This candidate is untested; we have not checked its interaction with COUNT
wrap-around or with message loss.

\textbf{Message coverage.} We repeated only EMM Information, which changes no
registration state. We did not test whether a repeated protected message
that does change state, such as a GUTI Reallocation Command or a
network-initiated Detach Request, is also processed twice.

\textbf{Evidence.} One representative run per condition, one build, null
ciphering, a simulated radio, and no measurement of timing sensitivity.
Integrity outcomes are taken from the UE's own log; we did not recompute the
MAC or verify the keys independently. A base-commit string cannot tell an
instrumented binary from a stock one, so we recorded which source each run
used. The Fedora build needed \texttt{-Wno-error=stringop-overflow} to
downgrade a GCC diagnostic, which we did not investigate.

\textbf{Reproducibility gap.} The released repository contains the testbed
configuration, runner, UE instrumentation patch, analysis tools and the
normal-attach results. The modified srsEPC used to produce the duplicates is
not yet released, and raw captures and logs stay private because they contain
subscriber material; SHA-256 hashes in each run's metadata identify them.

\textbf{Ethics.} Everything ran on one host with simulated radio and
synthetic credentials; nothing was transmitted over the air, and no
commercial network or device was involved.

\section{Related Work}
LTEInspector~\cite{hussain2018} combines a symbolic model checker and a
cryptographic protocol verifier to find attacks on LTE attach, detach and
paging, and validates them on a testbed; our experiment follows the same
pattern of checking a protocol property against a real implementation, on a
much smaller scale. Shaik et al.~\cite{shaik2016} demonstrate location leaks
and denial of service against LTE devices with low-cost equipment. Kim et
al.~\cite{kim2019} dynamically test the LTE control plane of commercial
networks and devices, including how they handle invalid and unprotected
control-plane messages, and DoLTEst~\cite{park2022} systematically generates
downlink negative test cases for LTE devices, including messages with invalid
security headers. Rupprecht et al.~\cite{rupprecht2019}
show that the lack of user-plane integrity protection in LTE enables
redirection attacks at layer two. Closest to our work, srsRAN issue
\#1580~\cite{srsissue1580} reports the same replay flaw for srsUE's 5G NAS;
other recent issues report NAS integrity and freshness problems in srsUE as
well. Our work is narrower than the papers above (one implementation, one
property) and complements the issue with a 4G EPS experiment that separates
delivery, verification, dispatch and state change.

\section{Conclusion}
srsUE rejected a protected NAS message from another security context but
accepted and processed an exact copy of a protected message from the current
context, and its receive COUNT moved backwards. The cause is that
\texttt{integrity\_check} stores the estimated COUNT without checking that it
is new. This confirms, on the 4G EPS path, a flaw already reported for the 5G
NAS~\cite{srsissue1580}, and by source inspection the current master branch
has the same code. Next we plan to test a fix, add our 4G evidence to the
upstream report, repeat the runs with
ciphering enabled, try protected messages that change registration state,
and release the EPC duplication patch.

\paragraph{Acknowledgment of AI use.} We used a generative AI assistant
(Claude, Anthropic) to help draft and edit the text and to help read the
srsRAN source. The authors checked every claim against the code, logs and
captures and take full responsibility for the content.

\paragraph{Reproducibility.} Testbed configuration, runner, UE
instrumentation, analysis and normal-attach results:
\url{https://github.com/saadkabiruddin/NASReplayLab}.

\end{document}